\documentclass[reprint,aps,prb,twocolumn,groupedaddress]{revtex4-2}
\usepackage{graphicx}
\usepackage{amsmath}
\usepackage{braket}
\usepackage{amsfonts}
\usepackage{ragged2e}
\usepackage{bm}
\usepackage{amsmath}
\usepackage{xcolor}
\usepackage{graphicx}
\usepackage{amssymb}
\newcommand{\invtriangle}{\mathord{\mathpalette\invtriangleaux\relax}}
\newcommand{\invtriangleaux}[2]{%
  \rotatebox[origin=c]{180}{$#1\triangle$}%
}

\newcommand{\violet}[1]{\textcolor{violet}{#1}}

\begin{document}
\raggedbottom

\title{Electric Dzyaloshinskii--Moriya interaction and ferroaxial phonon instability in ${\rm K_2Zr(PO_4)_2}$}
\author{Yu Xie, Rikuto Oiwa, and Satoru Hayami}
\affiliation{Graduate School of Science, Hokkaido University, Sapporo 060-0810, Japan}
\date{\today}

\begin{abstract}
The electric Dzyaloshinskii--Moriya (eDM) interaction, which describes antisymmetric couplings between atomic displacements, provides a mechanism for stabilizing noncollinear lattice distortions.
We investigate its role in the ferroaxial instability of ${\rm K_2Zr(PO_4)_2}$ by decomposing first-principles force constants into a symmetry-adapted multipole basis.
We demonstrate that the eDM interaction between nearest-neighbor {O$_{6i}$} atoms provides the largest negative contribution to the stiffness of the unstable zone-center $A_{2g}$ optical phonon mode.
This interaction couples in-plane oxygen displacements and is symmetry-allowed even in the nonferroaxial $P\bar{3}m1$ phase.
Removing the dominant eDM channel eliminates the $A_{2g}$ instability, whereas retaining the antisymmetric displacement couplings is essential for reproducing the first-principles phonon dispersions.
Our findings identify a microscopic origin of the ferroaxial phonon softening and establish a symmetry-based framework for evaluating antisymmetric lattice interactions in crystalline materials.
\end{abstract}
\maketitle

\section{Introduction}\label{sec_intro}

The magnetic Dzyaloshinskii--Moriya (DM) interaction is an antisymmetric exchange interaction that favors noncollinear spin configurations.
Originally proposed by Dzyaloshinskii to explain weak ferromagnetism~\cite{Dzialoshinskii1957,Dzyaloshinsky1958}, it was subsequently derived microscopically by Moriya~\cite{Moriya1960PRL,Moriya1960PR}.
The interaction between two spins $\bm S^a$ and $\bm S^b$ is expressed as
\begin{align}
U_{\rm DM}^{ab}=\bm D^{ab}\cdot(\bm S^a\times\bm S^b),
\label{eq_mdm_intro}
\end{align}
where the DM vector $\bm D^{ab}$ is constrained by the symmetry of the exchange path.
Microscopically, the interaction arises from spin--orbit coupling (SOC) in conjunction with electronic exchange processes and is generally linear in SOC to leading order~\cite{Moriya1960PR}.
The DM interaction plays a central role in weak ferromagnetism~\cite{Dzyaloshinsky1958,Moriya1960PR}, long-period helical magnetic order~\cite{BakJensen1980}, nonreciprocal magnon excitations~\cite{Udvardi_PhysRevLett.102.207204,Hayami_doi:10.7566/JPSJ.85.053705}, and the stabilization of magnetic skyrmion lattices~\cite{Muhlbauer2009, nagaosa2013topological}. These phenomena demonstrate how antisymmetric interactions governed by local crystal symmetry can stabilize noncollinear spin textures.

\begin{figure}[t]
\centering
\includegraphics[width=\linewidth]{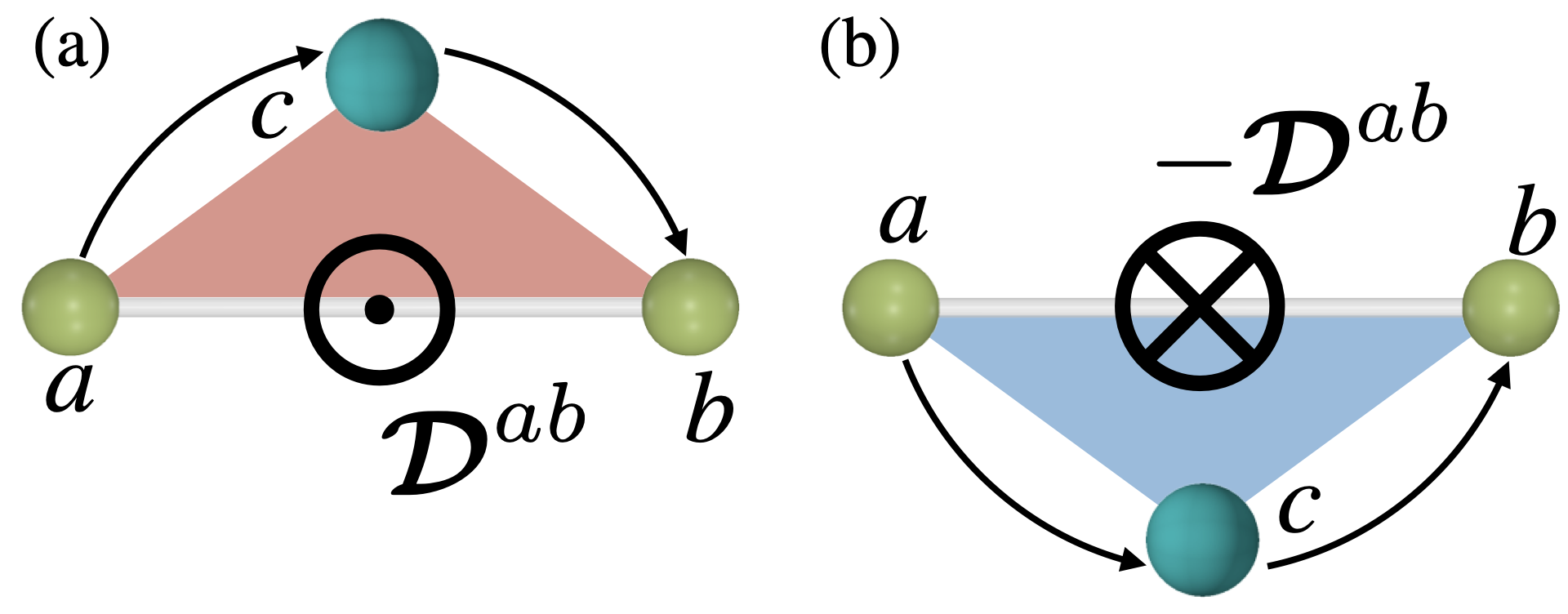}
\caption{\justifying
Dependence of an eDM coupling on the local atomic geometry.
The antisymmetric coupling between atomic displacements at sites $a$ and $b$ depends on their surrounding environment, represented here by an intermediate site $c$.
The mirror-related configurations in (a) and (b) have opposite components of $\bm{\mathcal D}^{ab}$ normal to the triangle. Dots and crosses indicate the outward and inward directions, respectively, and curved arrows trace the path through $c$.
}
\label{fig_DM}
\end{figure}

An analogous antisymmetric coupling between atomic displacements, termed the electric Dzyaloshinskii–Moriya (eDM) interaction, has recently been proposed~\cite{HJZhao_NatureMaterials2021,PChen_PRB2022}.
Its harmonic contribution can be expressed as
\begin{align}
U_{\rm eDM}^{ab}=\bm{\mathcal D}^{ab}\cdot(\bm u^a\times\bm u^b),
\label{eq_edm_intro}
\end{align}
where $\bm u^a$ and $\bm u^b$ denote mass-weighted atomic displacements from their reference positions, and $\bm{\mathcal D}^{ab}$ is an axial coupling vector.
Unlike the magnetic DM interaction, which involves spin degrees of freedom, the eDM interaction originates from the Cartesian-antisymmetric component of an interatomic force-constant matrix.
Its form and allowed components are determined by the local atomic environment and crystal symmetry.
Both $\bm S^a\times\bm S^b$ and $\bm u^a\times\bm u^b$ transform as axial vectors under spatial symmetry operations and reverse sign upon exchanging $a$ and $b$.
Consequently, $\bm{\mathcal D}^{ab}$ obeys the same spatial symmetry selection rules as the magnetic DM vector (Moriya's rules)~\cite{Moriya1960PR}.
In particular, an inversion center at the midpoint of the $a$--$b$ bond requires $\bm D^{ab} = \bm{\mathcal D}^{ab}=0$.
{Figure~\ref{fig_DM} schematically illustrates how the local atomic geometry constrains the eDM vector.
For the two mirror-related configurations, the component of the eDM vector normal to the triangle reverses sign.
}
Such interactions can arise from electronic hopping processes without relativistic SOC~\cite{PChen_PRB2022} and can exist even in centrosymmetric crystals.
These features suggest that eDM interactions may contribute to structural instabilities involving \violet{collective rotational lattice distortions}.

A particularly relevant example of rotational structural order is ferroaxial order, characterized by a time-reversal-even axial-vector order parameter~\cite{jin2020observation,Hlinka_PhysRevLett.113.165502,Hlinka_PhysRevLett.116.177602}.
In a centrosymmetric ferroaxial system, the ordered state breaks mirror symmetries that reverse the axial vector while preserving spatial inversion $\mathcal P$ and time reversal $\mathcal T$.
Consequently, ferroaxial order can emerge without spontaneous electric polarization or magnetization.
Ferroaxial ordering has been identified in various materials through experimental and theoretical studies~\cite{jin2020observation,Owen_PhysRevB.103.054104,Guo_PhysRevB.107.L180102,zeng2025photo,hayashida2020visualization,Hayashida_PhysRevMaterials.5.124409,yokota2022three,fang2023ferrorotational,Hasegawa_doi:10.7566/JPSJ.89.054602,hanate2021first,hanate2023space,hayami2023cluster,Xu_PhysRevB.105.184407,nagai2023chemicalSwitching,nagai2023chemical,Sekine_PhysRevMaterials.8.064406,singh2025ferroaxial}.
Its characteristic responses include antisymmetric thermopolarization~\cite{Nasu_PhysRevB.105.245125}, longitudinal spin currents~\cite{Roy_PhysRevMaterials.6.045004,Hayami_doi:10.7566/JPSJ.91.113702,yamanaka2026thermodynamic}, unconventional Hall effect~\cite{Hayami_PhysRevB.108.085124}, nonlinear transverse magnetization~\cite{inda2023nonlinear,du2025electrotoroidicity}, piezoresistivity~\cite{Day_PhysRevLett.134.016401}, and other rotational responses~\cite{kirikoshi2023rotational,he2026universal}.
The coupling of ferroaxial order to other degrees of freedom also gives rise to electrogyration~\cite{cheong2021permutable,cheong2022linking,hayami2023chiral,hayashida2020visualization,Martinez2025ferroaxial}, piezoaxial coupling for strain-induced domain selection~\cite{oiwa2026piezoaxial}, and surface-induced selection of chiral domains~\cite{hayami2025chirality}.
Recent studies have demonstrated the switching of ferroaxial domains through circularly driven terahertz phonons~\cite{zeng2025photo}, proposed the generation of ferroaxial moments by geometry-induced electric-field gradients~\cite{AI_arxiv_2026}, and revealed ferroaxial-order-induced Raman optical activity in centrosymmetric NiTiO$_3$~\cite{Kusuno2026}.
These findings highlight the diverse manifestations of ferroaxial order and the importance of structural degrees of freedom in ferroaxial phenomena.

From the viewpoint of multipole theory, ferroaxial order is characterized by an electric toroidal dipole, which can arise from circulating electric polarizations, combinations of orbital and spin angular momenta, and cluster orbital configurations~\cite{dubovik1975multipole,dubovik1986axial,Bhowal_PhysRevResearch.6.043141,Inda_PhysRevB.111.L041104,oiwa2025predominant}.
{
While these descriptions clarify the microscopic manifestations of ferroaxial order, the role of antisymmetric lattice interactions in its formation has yet to be established.
}

We investigate this issue in ${\rm K_2Zr(PO_4){_2}}$, which undergoes a ferroaxial transition near 700~K from $P\bar{3}m1$ ($D{_{3d}}$) to $P\bar{3}$ ($C_{3i}$)~\cite{yamagishi2023ferroaxial}.
The oxygen-site geometry relevant to the eDM analysis is illustrated in Appendix~\ref{app_structure}.
The transition involves rotations of PO$_4$ tetrahedra and ZrO$_6$ octahedra that break the vertical mirror symmetries while preserving inversion and threefold rotational symmetry.
The opposite signs of the rotation angle $\varphi$ distinguish the two ferroaxial domains.
Although previous studies have examined the associated electronic structures~\cite{Bhowal_PhysRevResearch.6.043141,YX_PRB_2026}, {the microscopic
origin of the ferroaxial phonon softening in this compound remains to be clarified.} 

To identify the lattice interactions responsible for the ferroaxial phonon instability, we decompose first-principles force constants into a symmetry-adapted multipole basis (SAMB)~\cite{Kusunose_PhysRevB.107.195118}.
Including antisymmetric displacement couplings associated with the eDM interaction is essential for reproducing the first-principles phonon dispersions in both structural phases.
We find that the nearest-neighbor O$_{6i}$–O$_{6i}$ eDM interaction provides the largest negative contribution to the stiffness of the unstable zone-center $A_{2g}$ phonon mode.
This interaction is symmetry-allowed in the nonferroaxial phase, and removing it eliminates the $A_{2g}$ instability.

The remainder of this paper is organized as follows.
Section~\ref{sec_Allowedsambs} introduces the multipole representation of the force constants, and Sec.~\ref{sec_dftres} presents the first-principles phonon dispersions. The reconstructed phonon models and mode-resolved eDM contributions are analyzed in Sec.~\ref{sec_mainres}. Section~\ref{sec_conc} summarizes the results.

\section{Multipole representation of the force constants}\label{sec_Allowedsambs}
\subsection{Mass-weighted force constants and eDM interactions}

We begin by expressing the harmonic lattice interactions in terms of mass-weighted force constants.
Let $\bm x^a$ and $m_a$ denote the physical displacement and mass of atom $a$, respectively, where the site index $a$ includes the unit-cell index.
 Using the mass-weighted displacement $\bm u^a=\sqrt{m_a}\bm x^a$, we write the harmonic potential energy as
\begin{align}
U&=\frac{1}{2}\sum_{a,b}(\bm u^a)^{\rm T}\Phi^{ab}\bm u^b,
\label{eq_harmonic}\\
\Phi^{ab}_{\alpha\beta}&=\frac{1}{\sqrt{m_am_b}}
\frac{\partial^2 U}{\partial x^a_\alpha\partial x^b_\beta},
\label{eq_mass_weight}
\end{align}
where $\alpha,\beta=x,y,z$.
The equality of mixed derivatives requires $\Phi^{ab}=(\Phi^{ba})^{\rm T}$, but does not impose Cartesian symmetry on each interatomic block.
Thus, the force constants generally contain both Cartesian-symmetric and Cartesian-antisymmetric couplings.

To classify these couplings, we employ the SAMB formalism~\cite{Kusunose_PhysRevB.107.195118}.
The basis consists of electric ($Q$), magnetic ($M$), magnetic toroidal ($T$), and electric toroidal ($G$) multipoles~\cite{Hayami_PhysRevB.98.165110,kusunose2022generalization,hayami2024unified}.
Each operator $X^\Gamma_{l\gamma}$ is labeled by its multipole type $X{=Q,M,T,G}$, rank $l$, irreducible representation (IR) $\Gamma$ and its component $\gamma$.
The inversion parity is $(-1)^l$ for $Q$ and $T$ and $(-1)^{l+1}$ for $M$ and $G$.
Under time reversal, $Q$ and $G$ are even, while $M$ and $T$ are odd.

The $3\times3$ matrices acting on the Cartesian displacement components are spanned by nine inversion-even atomic SAMBs: six real symmetric electric ($X=Q$) matrices,%
 \begin{align}
 \begin{split}
 &
  Q_0^{\rm (a)}
 =
 \frac{1}{\sqrt{3}}
 \begin{pmatrix}
 1&0&0\\
 0&1&0\\
 0&0&1\\
 \end{pmatrix}, \,
 Q_{u}^{\rm (a)}
 =
\frac{1}{\sqrt{6}}
 \begin{pmatrix}
 -1&0&0\\
 0&-1&0\\
 0&0&2\\
 \end{pmatrix}, \\
&
  Q^{\rm (a)}
 _{v}=
\frac{1}{\sqrt{2}}
 \begin{pmatrix}
 1&0&0\\
 0&-1&0\\
 0&0&0\\
 \end{pmatrix}, \,
  Q_{yz}^{\rm (a)}
 =
 \frac{1}{\sqrt{2}}
 \begin{pmatrix}
 0&0&0\\
 0&0&1\\
 0&1&0\\
 \end{pmatrix}, \\
&  Q_{zx}^{\rm (a)}
 =
 \frac{1}{\sqrt{2}}
 \begin{pmatrix}
 0&0&1\\
 0&0&0\\
 1&0&0\\
 \end{pmatrix}, \,
  Q_{xy}^{\rm (a)}
 =
 \frac{1}{\sqrt{2}}
 \begin{pmatrix}
 0&1&0\\
 1&0&0\\
 0&0&0\\
 \end{pmatrix},%
   \end{split}
 \end{align}
and three imaginary antisymmetric magnetic ($X=M$) matrices~\cite{xie2026effective},
 \begin{align}
  \begin{split}
 &
  M^{\rm (a)}
 _{x}=
\frac{1}{\sqrt{2}}
 \begin{pmatrix}
 0&0&0\\
 0&0&i\\
 0&-i&0\\
 \end{pmatrix}, \,
  M_{y}^{\rm (a)}
 =
 \frac{1}{\sqrt{2}}
 \begin{pmatrix}
 0&0&-i\\
 0&0&0\\
 i&0&0\\
 \end{pmatrix}, \\
 &
  M_{z}^{\rm (a)}
 =
 \frac{1}{\sqrt{2}}
 \begin{pmatrix}
 0&i&0\\
 -i&0&0\\
 0&0&0\\
 \end{pmatrix},
  \end{split}
 \label{eq_Qxyzx}
 \end{align}
where the superscript (a) denotes the atomic multipoles.
Here, $Q_0^{\rm(a)}$ is the electric monopole. The other five electric matrices are quadrupoles, and the three magnetic matrices are dipoles.
These nine matrices form an orthonormal Hermitian basis set.
{
The electric matrices span the real symmetric sector, whereas the magnetic matrices, multiplied by $i$, span the real antisymmetric sector of an interatomic force-constant block.
}
Although the atomic magnetic-dipole matrices are time-reversal odd, their products with appropriate bond-cluster operators yield time-reversal-even harmonic interactions, as discussed below.

\begin{figure}[t]
\centering
\includegraphics[width=\linewidth]{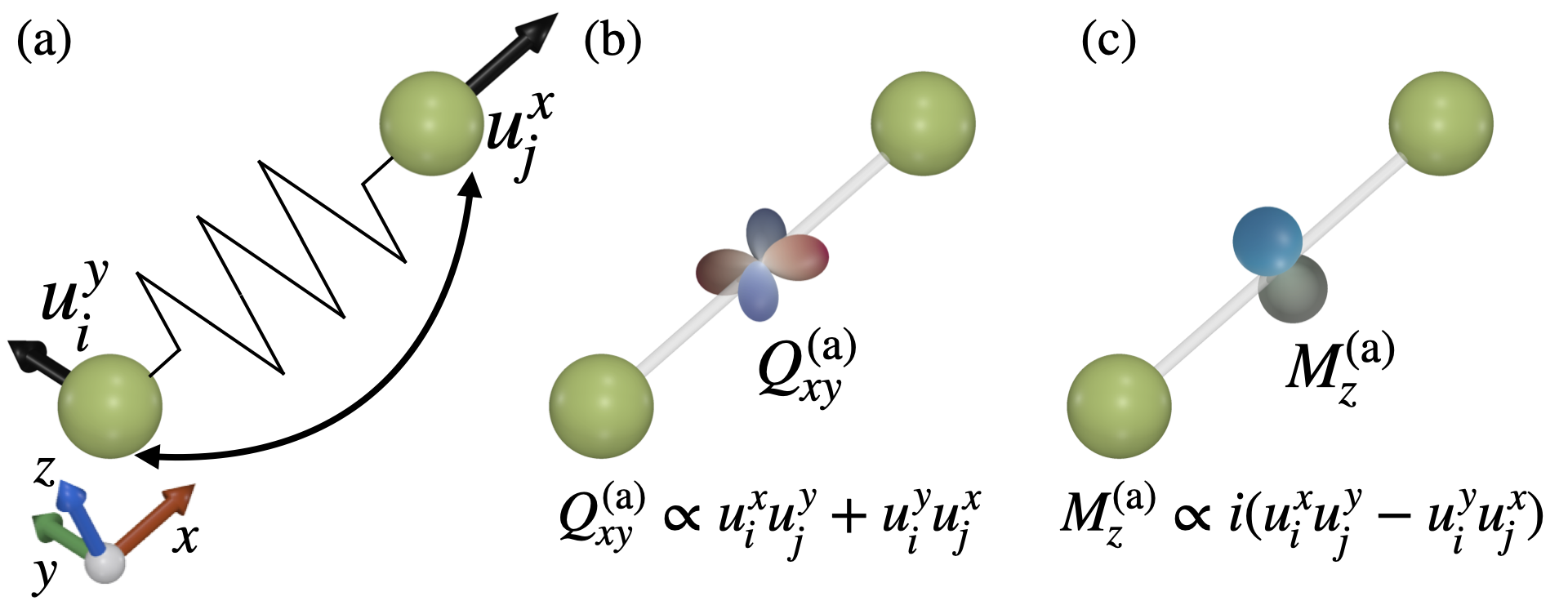}
\caption{\justifying
Atomic multipoles representing off-diagonal displacement couplings. (a) Coupling between the $x$ and $y$ displacements at sites $i$ and $j$.
(b) The electric quadrupole $Q_{xy}^{\rm(a)}$ represents the symmetric combination $u_i^xu_j^y+u_i^yu_j^x$.
(c) The magnetic dipole $M_z^{\rm(a)}$ represents the antisymmetric combination $u_i^xu_j^y-u_i^yu_j^x$, corresponding to the $z$ component of the eDM vector.
}
\label{fig_spring_samb}
\end{figure}

Figure~\ref{fig_spring_samb} illustrates this decomposition for an off-diagonal coupling in the $xy$ plane.
The quadrupole $Q_{xy}^{\rm(a)}$ gives the symmetric combination of $x$ and $y$ displacements, while the dipole $ M_z^{\rm(a)}$ represents their antisymmetric combination.
The latter corresponds to the displacement cross product in the eDM interaction.
Defining the Cartesian-antisymmetric force-constant block as
\begin{align}
\Phi^{{\rm A},ab}_{\alpha\beta}
&=\frac{\Phi^{ab}_{\alpha\beta}-\Phi^{ab}_{\beta\alpha}}{2},
\label{eq_antisym}\\
\bm{\mathcal D}^{ab}
&=\bigl(\Phi^{{\rm A},ab}_{yz},\Phi^{{\rm A},ab}_{zx},\Phi^{{\rm A},ab}_{xy}\bigr),
\label{eq_DMvector}
\end{align}
we obtain
\begin{align}
\Phi^{{\rm A},ab}
&=\frac{\sqrt{2}}{i}\sum_{\gamma=x,y,z}\mathcal D^{ab}_\gamma M^{\rm(a)}_\gamma.
\label{eq_DM_samb}
\end{align}
The corresponding interatomic energy is
\begin{align}
(\bm u^a)^{\rm T}\Phi^{{\rm A},ab}\bm u^b
=\bm{\mathcal D}^{ab}\cdot(\bm u^a\times\bm u^b),
\label{eq_DM_energy}
\end{align}
which has the eDM form~\cite{HJZhao_NatureMaterials2021,PChen_PRB2022}.
The Hessian symmetry further gives $\bm{\mathcal D}^{ba}=-\bm{\mathcal D}^{ab}$, ensuring that the pair energy is invariant under site exchange.
{Thus, Cartesian antisymmetry within an individual interatomic block is compatible with the symmetry of the full harmonic force-constant matrix under the simultaneous exchange of site and Cartesian indices.}

\subsection{Site and bond clusters}
While the atomic SAMBs describe the Cartesian structure of displacement couplings, their spatial distribution is represented by site- and bond-cluster SAMBs, denoted by $Y_l^{\rm(s)}$ and $Y_l^{\rm(b)}$, respectively~\cite{Suzuki_PhysRevB.95.094406,Hayami_PhysRevB.102.144441,Kusunose_PhysRevB.107.195118}.
The site-cluster SAMBs describe on-site contributions, whereas the bond-cluster SAMBs specify the spatial patterns of intersite couplings.
Electric cluster matrices are symmetric under exchange of the site indices. Imaginary magnetic and magnetic-toroidal bond matrices are antisymmetric.
{Combining these bond matrices with imaginary antisymmetric atomic matrices yields real symmetric composite matrices in the combined site--displacement space.
The resulting operators describe Cartesian-antisymmetric interatomic couplings without breaking time-reversal symmetry.}

The composite SAMBs $\mathbb Z_j$ are constructed from atomic and cluster operators according to the point-group multiplication rules.
Since the harmonic force-constant matrix preserves time-reversal symmetry, only time-reversal-even composite operators belonging to the totally symmetric representation are allowed.
In the nonferroaxial $P\bar{3}m1$ phase with point group $D_{3d}$, these operators transform as $A_{1g}$.
In particular, both the atomic and bond-cluster magnetic dipoles $M_z$ belong to $A_{2g}$ and are odd under time reversal.
Their product is therefore time-reversal even and transforms as $A_{2g}\otimes A_{2g}=A_{1g}$, allowing the eDM interaction examined in Sec.~\ref{sec_mainres}.
In the ferroaxial $P\bar{3}$ phase, the symmetry is reduced to $C_{3i}$, where both $A_{1g}$ and $A_{2g}$ of the parent phase reduce to $A_g$.
Consequently, additional time-reversal-even composite operators transforming as $A_{2g}$ under the parent symmetry become allowed.

\section{First-principles phonon dispersions}\label{sec_dftres}

\begin{figure}[t]
\centering
\includegraphics[width=\linewidth]{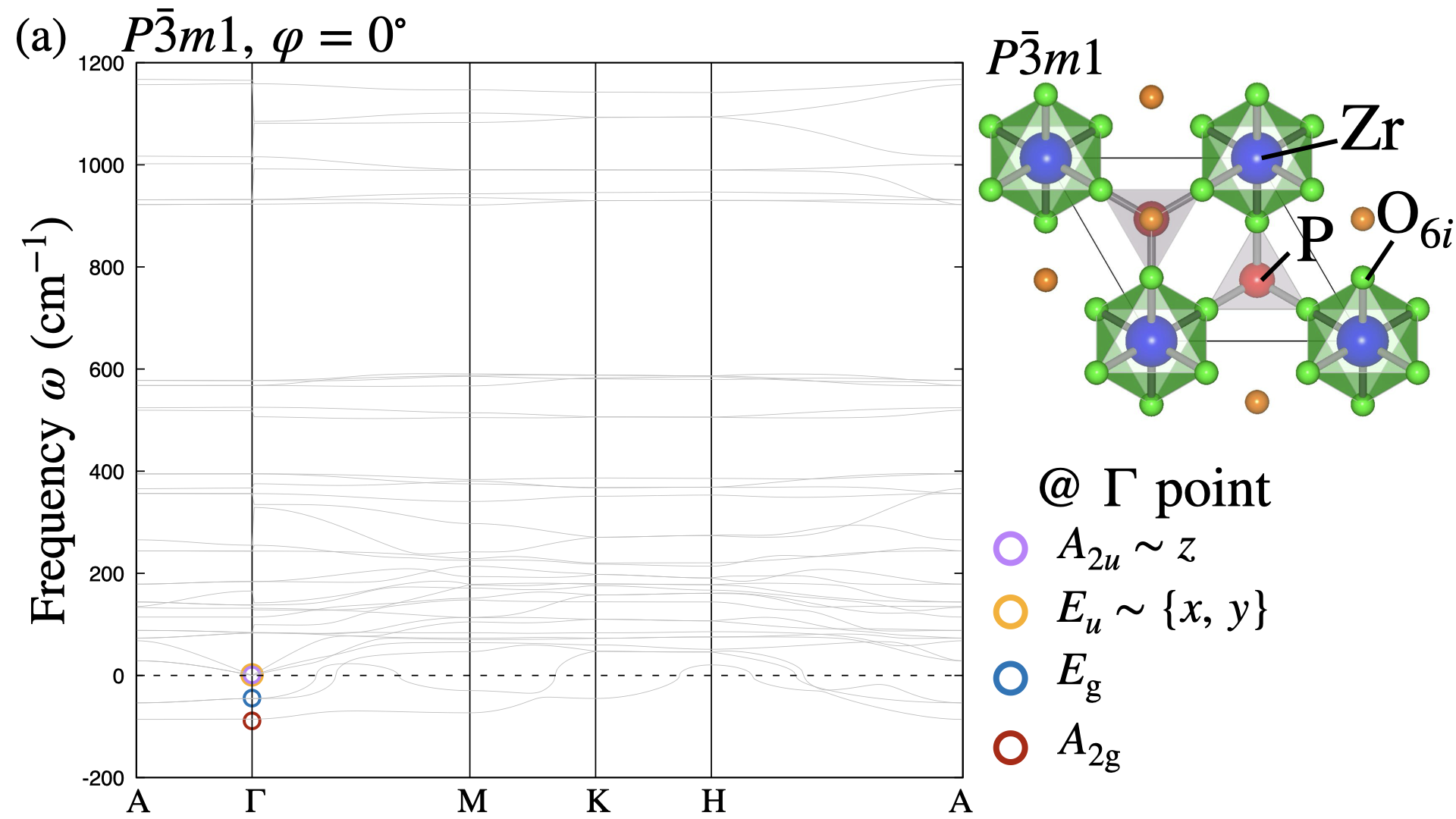}
\includegraphics[width=\linewidth]{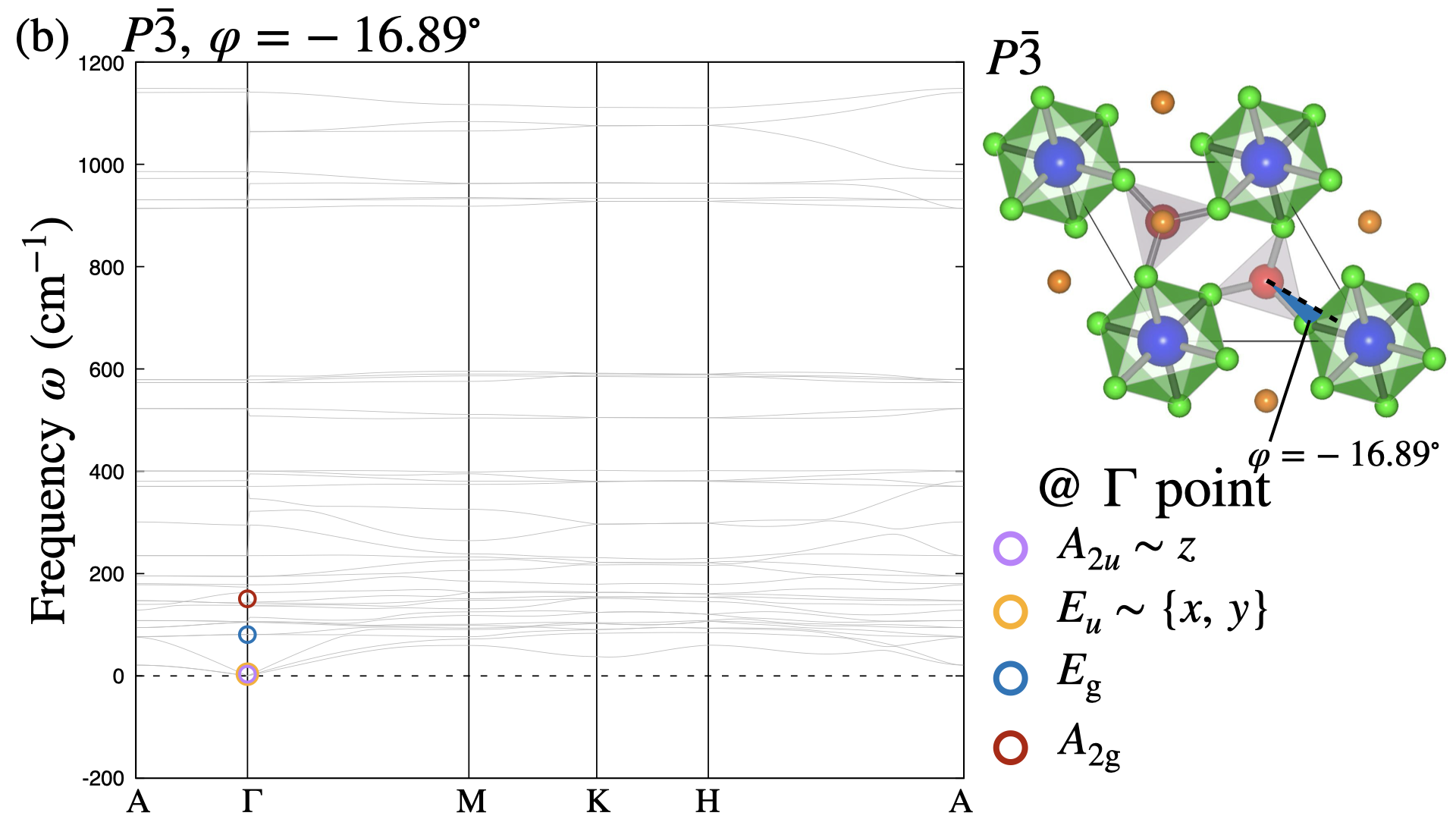}
\caption{\justifying
First-principles phonon dispersions of ${\rm K_2Zr(PO_4)_2}$ in (a) the nonferroaxial $P\bar{3}m1$ structure ($\varphi=0^\circ$) and (b) the ferroaxial $P\bar{3}$ structure ($\varphi=-16.89^\circ$).
Gray curves show the DFT dispersions; the corresponding structures are shown on the right, with the $\varphi<0$ domain illustrated in (b). Imaginary frequencies are plotted as negative values. Blue, red, green, and orange spheres 
{denote} Zr, P, 
{O$_{6i}$}, and 
{O$_{2d}$}, respectively{,} 
while the K atoms are positioned underneath the P and 
{O$_{2d}$} atoms.
At $\Gamma$ the point, purple and orange circles mark the $A_{2u}$ and $E_u$ acoustic modes of the parent phase, respectively, whereas blue and red circles mark its unstable $E_g$ and $A_{2g}$ optical modes, respectively.
In the ferroaxial phase, the corresponding modes transform as $A_u$, $E_u$, $E_g$, and $A_g$, respectively.
}
\label{fig_band}
\end{figure}

We calculate the phonon dispersions of ${\rm K_2Zr(PO_4)_2}$ using density-functional theory (DFT) to examine the ferroaxial instability.
The calculations are performed with Quantum ESPRESSO~\cite{Giannozzi_2009}, using the PBE exchange-correlation functional and scalar-relativistic optimized norm-conserving Vanderbilt pseudopotentials~\cite{ONCV_PRB_2013} from PseudoDojo~\cite{VANSETTEN201839}.
For the nonferroaxial $P\bar{3}m1$ reference structure, we use the experimental lattice parameters $a=5.3233$~\AA\ and $c=8.8361$~\AA, with $\varphi=0^\circ$~\cite{yamagishi2023ferroaxial}.
For the ferroaxial $P\bar{3}$ phase, relaxation of the lattice parameters and internal atomic coordinates yields $a=5.2759$~\AA, $c=9.0651$~\AA, and $|\varphi|=16.89^\circ$.
The convergence thresholds for the total-energy change and ionic forces during structural relaxation are set to $1\times10^{-6}~{\rm Ry}$ and $1\times10^{-5}~{\rm Ry/bohr}$, respectively.
The magnitude of the optimized angle is close to the experimental value of approximately $17^\circ$ at 300~K~\cite{yamagishi2023ferroaxial}.
The two symmetry-related ferroaxial domains have opposite signs of $\varphi$, corresponding to opposite senses of rotation of the PO$_4$ tetrahedra; the $\varphi<0$ domain is illustrated in Fig.~\ref{fig_band}(b).

We perform self-consistent calculations for the nonferroaxial structure and both ferroaxial domains with a plane-wave cutoff of 100~Ry, a total-energy convergence threshold of $1\times10^{-14}$~Ry, and a $12\times12\times6$ $\bm k$-point mesh.
The phonon dynamical matrices are evaluated on a $3\times3\times2$ $\bm q$-point mesh, from which real-space interatomic force-constant are obtained for the interpolated phonon dispersions.

Figure~\ref{fig_band} compares the calculated phonon dispersions of the nonferroaxial and ferroaxial structures.
In the nonferroaxial phase [Fig.~\ref{fig_band}(a)], the zone-center $A_{2g}$ optical mode and the doubly degenerate $E_g$ optical mode exhibit imaginary frequencies, indicating negative harmonic curvatures along these distortions{.} 
The occurrence of an unstable rotational phonon mode is consistent with previous first-principles calculations for this compound~\cite{yamagishi2023ferroaxial}.
The $A_{2g}$ mode corresponds to the ferroaxial distortion involving rotations about the crystallographic $c$ axis, whereas the doubly degenerate $E_g$ mode transforms like rotations about axes lying in the basal plane.
In the relaxed ferroaxial structure [Fig.~\ref{fig_band}(b)], the corresponding $A_g$ and $E_g$ modes have real frequencies{, indicating that these distortions are harmonically stable. 
The three acoustic modes approach zero frequency at $\Gamma$ in both phases.} 
The calculated dispersions thus reveal harmonic instabilities of the nonferroaxial reference structure, whereas no imaginary frequencies appear along the plotted high-symmetry path for the relaxed ferroaxial structure.
We focus below on the $A_{2g}$ mode to identify the force-constant components responsible for the ferroaxial instability.
The finite-temperature transition is beyond the scope of the present harmonic analysis.

\section{Results and discussion}\label{sec_mainres}
We apply the multipole representation introduced in Sec.~\ref{sec_Allowedsambs} to the first-principles force constants obtained in Sec.~\ref{sec_dftres}.
We first examine the role of antisymmetric interatomic couplings in reconstructing the phonon dispersions.
We then evaluate the contributions of individual SAMBs to the unstable $A_{2g}$ mode and identify the dominant eDM interaction.

\subsection{Symmetry-adapted phonon model and eDM interactions}
The primitive cell contains 13 atoms and hence 39 displacement components.
For each lattice translation $\bm R$, the mass-weighted interatomic force-constant matrix $\Phi^{\rm DFT}(\bm R)$ has dimensions $39\times39$.
We construct a symmetry-adapted phonon (SP) model $\Phi^{\rm SP}$ by projecting the first-principles force constants $\Phi^{\rm DFT}$ onto the composite SAMBs $\mathbb Z_j$ generated using MultiPie~\cite{Kusunose_PhysRevB.107.195118}, following the symmetry-adapted modeling framework~\cite{oiwa2025symmetry}:
\begin{align}
\Phi^{\rm SP}(\bm R)
&=\sum_{j:\,\Gamma_j\in\{A_{1g},A_{2g}\}}z_j\mathbb Z_j(\bm R),
\label{eq_D_samb}\\
z_j&=\sum_{\bm R}{\rm Tr}\bigl[\mathbb Z_j^\dagger(\bm R)\Phi^{\rm DFT}(\bm R)\bigr].
\label{eq_zj}
\end{align}
The SAMBs are orthonormal under the inner product summed over lattice translations, with the same real-space index convention used for $\Phi$ and $\mathbb Z_j$.
The coefficients $z_j$ inherit the units of the mass-weighted force constants, ${\rm Ry}/({\rm bohr}^2\,{\rm amu})$, where ${\rm bohr}$ is the Bohr radius.
We retain both the parent $A_{1g}$ and $A_{2g}$ representations to describe the two structural phases within a common basis.
In the nonferroaxial phase, the $A_{2g}$ coefficients vanish by symmetry.

To resolve the contributions from different atomic pairs, we decompose the SP force constants into intersite and on-site terms:
\begin{align}
\Phi^{\rm SP}&=\Phi_{\rm inter}+\Phi_{\rm on},
\label{eq_D_samb_2}\\
\Phi_{\rm inter}&=\sum_{n=1}^{200}\sum_{\langle M,N\rangle}\Phi_{\rm inter}^{(M-N,n)},
\label{eq_D_hopping}\\
\Phi_{\rm on}&=\sum_M\Phi_{\rm on}^{(M)},
\label{eq_D_onsite}
\end{align}
where $M,N\in\{{\rm K,Zr,P,O}_{6i},{\rm O}_{2d}\}$ distinguish the atomic species and inequivalent oxygen sites.
For each atomic pair $M$--$N$, the index $n$ labels a symmetry-equivalent bond cluster, ordered by bond length. 
We retain up to 200 bond clusters per atomic pair to cover the range of the first-principles force constants.
The on-site terms act within a single atom in the home cell.

Translational invariance imposes the acoustic sum rule (ASR), which, for the mass-weighted force constants in Eq.~\eqref{eq_mass_weight}, reads
\begin{align}
\sum_b\sqrt{m_b}\,\Phi^{ab}&=0,\qquad
\Phi^{aa}=-\sum_{b\ne a}\sqrt{\frac{m_b}{m_a}}\,\Phi^{ab},
\label{eq_asr}
\end{align}
where $b$ runs over atoms in all cells.
The mass factors arise because a uniform physical translation corresponds to $\bm u^b\propto\sqrt{m_b}$.
The ASR relates the on-site and intersite force constants and ensures three zero-frequency acoustic modes at $\Gamma$.

To illustrate the limitation of retaining only Cartesian-symmetric couplings, we consider a pairwise spring model expressed in terms of relative physical displacements:
\begin{align}
U_{\rm spr} &{=\frac14\sum_{a\ne b} (\Delta\bm x^{ab})^{\rm T} k^{ab}\Delta\bm x^{ab},}
\label{eq_spring}\\
\Delta\bm x^{ab} &=\bm x^a-\bm x^b.
\nonumber
\end{align}
Here $k^{ab}=k^{ba}$ denotes the spring-stiffness matrix for the pair $(a,b)$, which is symmetric in Cartesian indices, $(k^{ab})^{\rm T}=k^{ab}$.
The factor $1/4$ avoids double counting of atomic pairs.
Consequently, this pairwise spring representation retains only Cartesian-symmetric force-constant blocks, which are expressed in terms of the atomic electric monopole and quadrupoles.
It therefore cannot describe the eDM interaction in Eq.~\eqref{eq_DM_energy}, which originates from Cartesian-antisymmetric interatomic force-constant blocks.

\begin{figure*}[t]
\centering
\includegraphics[width=\textwidth]{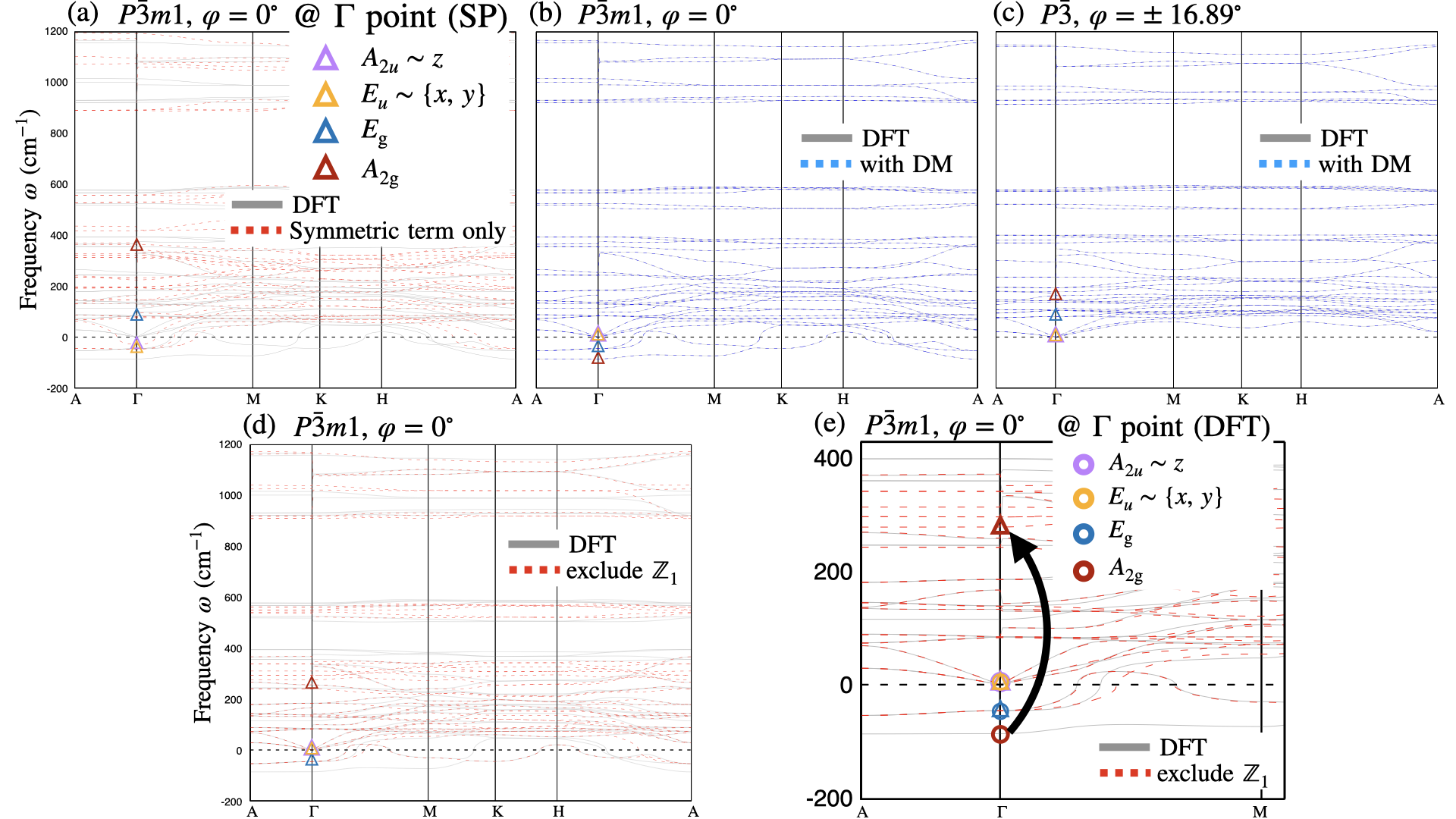}
\caption{\justifying
Phonon dispersions obtained from DFT (gray curves) and the symmetry-adapted phonon (SP) models (dashed curves).
(a) Reconstruction using only Cartesian-symmetric interatomic couplings in the nonferroaxial $P\bar{3}m1$ phase (red dashed curves).
(b), (c) Full SP models including the eDM couplings (labeled \textit{with DM} in the panels) for the nonferroaxial $P\bar{3}m1$ and ferroaxial $P\bar{3}$ phases, respectively (blue dashed curves).
(d) Phonon dispersion of the nonferroaxial phase after removing the nearest-neighbor O$_{6i}$--O$_{6i}$ eDM channel $\mathbb Z_1^{(A_{1g})}$ from the full SP model (red dashed curves).
(e) Enlarged low-frequency region of (d); the arrow highlights the hardening of the $A_{2g}$ optical mode.
Circles and triangles denote the selected DFT and SP modes at $\Gamma$, respectively.
Purple, orange, blue, and red identify the parent $A_{2u}$, $E_u$, $E_g$, and $A_{2g}$ representations, respectively; the corresponding labels in $P\bar{3}$ are $A_u$, $E_u$, $E_g$, and $A_g$.
Imaginary frequencies are plotted as negative values.
}
\label{fig_fitting}
\end{figure*}

We first reconstruct the force constants matrix using Eq.~(\ref{eq_D_samb}), retaining only the SAMBs constructed from the symmetric atomic electric monopole and quadrupoles, yielding 7,802 basis elements.
As shown by the red dashed curves in Fig.~\ref{fig_fitting}(a), the resulting phonon dispersions deviate substantially from the original DFT results for the nonferroaxial phase.
In particular, the unstable $A_{2g}$ optical mode becomes stable, while the acoustic modes acquire nonzero frequencies at $\Gamma$.
The latter indicates that the restricted SAMB projection does not preserve the ASR.
{Although the pairwise spring model in Eq.~\eqref{eq_spring} satisfies the ASR by construction, the restricted SAMB projection does not necessarily preserve it. Thus, the ASR violation should be distinguished from the absence of Cartesian-antisymmetric interactions.}

We quantify the difference between the DFT and 
{SP} dispersions:
\begin{align}
{\Delta\omega_\mu}
&{=\left|\widetilde{\omega}^{\rm DFT}_\mu
-\widetilde{\omega}^{\rm SP}_\mu\right|},\nonumber\\
{\overline{\Delta\omega}}
&{=\frac{1}{N_\mu}\sum_\mu\Delta\omega_\mu},\nonumber\\
{\Delta\omega_{\max}}
&{=\max_\mu\Delta\omega_\mu},
\label{eq_error}
\end{align}
where $\mu=(n,\bm q)$ labels a phonon branch $n$ and a sampled wave vector $\bm q$.
The total number of frequencies considered is $N_{\mu}=39\times501=19539$, corresponding to 39 branches on 501 wave vectors.
To treat stable and unstable modes consistently, we define the signed frequency as $\widetilde{\omega}_\mu=\operatorname{sgn}(\lambda_\mu)\sqrt{|\lambda_\mu|}$, where $\lambda_\mu$ is the corresponding dynamical-matrix eigenvalue after conversion to squared wavenumber units $(\mathrm{cm}^{-1})^2$.
Thus, imaginary modes are represented by negative real values, as in Fig.~\ref{fig_fitting}.
Both $\overline{\Delta\omega}$ and $\Delta\omega_{\max}$ have units of $\mathrm{cm}^{-1}$.
The symmetric-only reconstruction gives $\overline{\Delta\omega}=3.90\times10^1~{\mathrm{cm}^{-1}}$ and $\Delta\omega_{\max}=1.20\times 10^2~{\mathrm{cm}^{-1}}$. For each wave vector $\bm q$, the phonon frequencies of the DFT and SP models are independently sorted in ascending order before evaluating the deviations.
This comparison quantifies the overall agreement between the phonon spectra without requiring a one-to-one correspondence between individual phonon eigenvectors.

Including the antisymmetric atomic SAMBs increases the basis size to 23,698, including 11,482 elements belonging to the parent $A_{2g}$ representation.
The resulting full SP model reproduces the DFT phonon dispersions in both the nonferroaxial and ferroaxial phases [Figs.~\ref{fig_fitting}(b) and \ref{fig_fitting}(c)].
In particular, it reproduces the unstable $A_{2g}$ mode in the parent phase, the stable optical modes in the ferroaxial phase, and the acoustic modes approaching zero frequency at $\Gamma$.

The corresponding absolute frequency deviations for the full SP model are
\begin{align}
\overline{\Delta\omega}
&=\begin{cases}
\mathrm{2.60\times10^{-5}}\;\mathrm{cm}^{-1},&\varphi=0^\circ,\\
\mathrm{2.54\times10^{-5}}\;\mathrm{cm}^{-1},&\varphi=-16.89^\circ,
\end{cases}\\
\Delta\omega_{\max}
&=\begin{cases}
\mathrm{9.29\times10^{-4}}\;\mathrm{cm}^{-1},&\varphi=0^\circ,\\
\mathrm{5.27\times10^{-4}}\;\mathrm{cm}^{-1},&\varphi=-16.89^\circ.
\end{cases}
\label{eq_error_values}
\end{align}

The comparison indicates that the Cartesian-antisymmetric interatomic couplings are necessary to reproduce the original first-principles phonon dispersions accurately within the present symmetry-adapted reconstruction.
We next examine their individual contributions to the ferroaxial phonon instability.

\subsection{Dominant eDM contribution to the ferroaxial mode}
\begin{figure*}[t]
\centering
\includegraphics[width=0.49\textwidth]{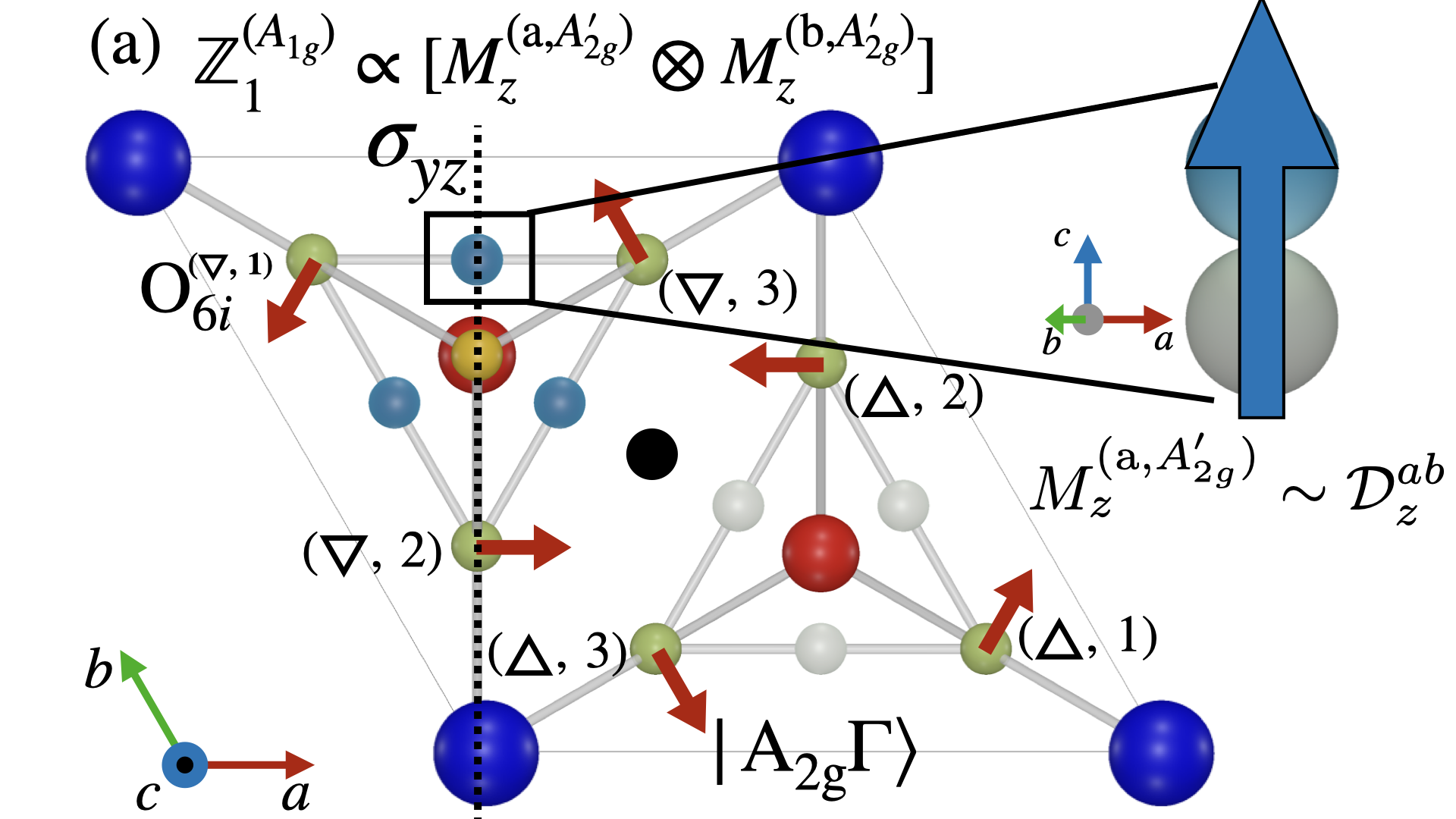}
\includegraphics[width=0.49\textwidth]{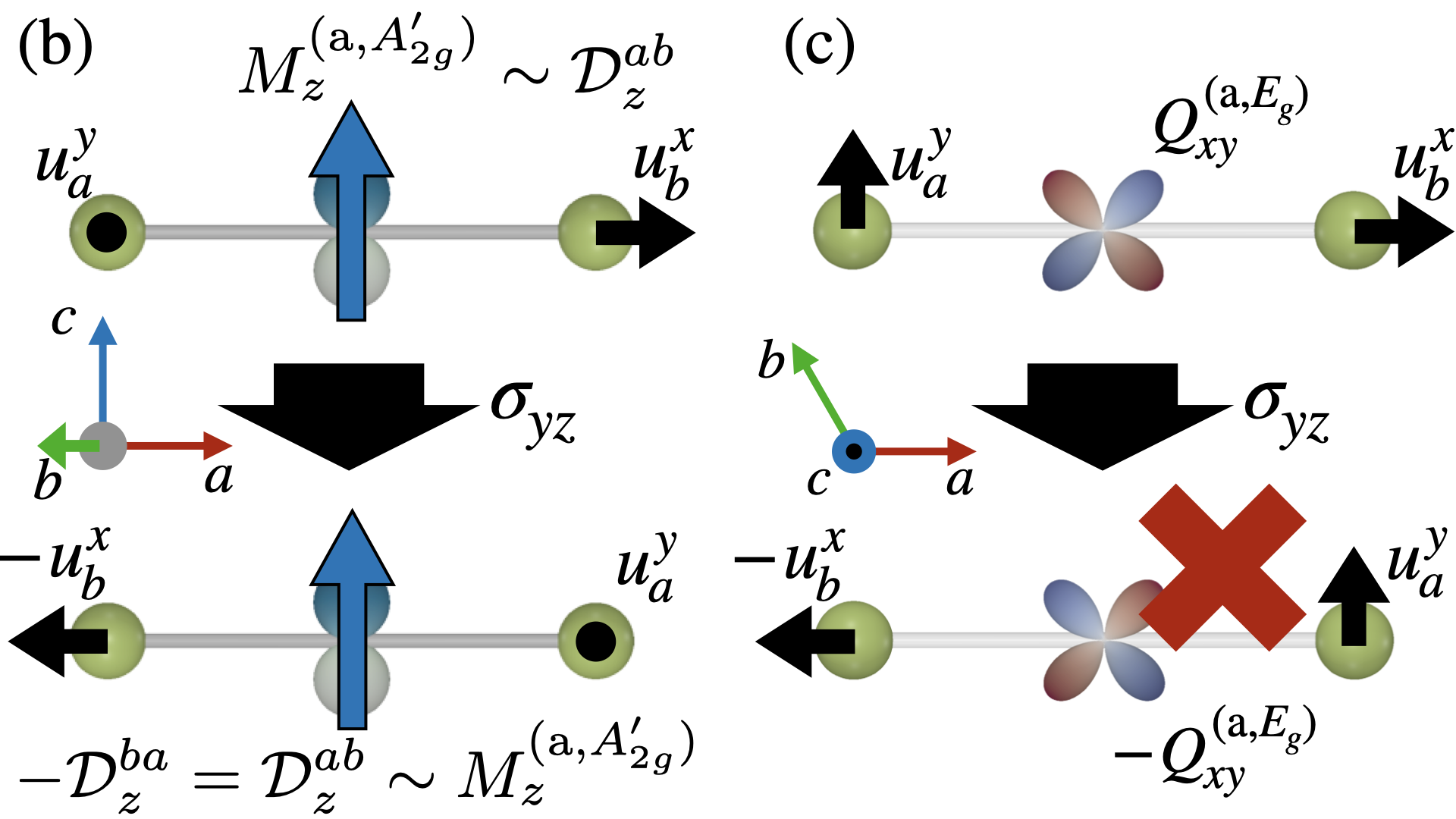}
\caption{\justifying
Dominant eDM channel and its relation to the ferroaxial displacement mode.
(a) Nearest-neighbor O$_{6i}$--O$_{6i}$ bond pattern of $\mathbb Z_1^{(A_{1g})}\propto M_z^{({\rm a},A_{2g}')}\otimes M_z^{({\rm b},A_{2g}')}$.
Red arrows indicate the $A_{2g}$ displacement pattern, the black dot marks the inversion center, and the dashed line indicates the $\sigma_{yz}$ mirror plane.
The enlarged bond-center symbol represents the atomic magnetic dipole $M_z^{\rm(a)}$, corresponding to the $z$ component of the eDM vector $\mathcal D_z^{ab}$.
The prime denotes time-reversal-odd basis factors; their product is time-reversal even.
(b) Mirror transformation of the eDM coupling.
The reversal of the axial $z$ component is compensated by the exchange of the bond endpoints, leaving the interaction invariant.
(c) The symmetric $Q_{xy}^{\rm(a)}$ coupling is odd under the same mirror operation and is forbidden on this mirror-invariant bond.
}
\label{fig_samb}
\end{figure*}

The unstable zone-center $A_{2g}$ mode in the parent phase involves in-plane displacements of the O$_{6i}$ atoms that rotate the oxygen triangles, as shown by the red arrows in Fig.~\ref{fig_samb}(a).
This displacement pattern has the symmetry of the ferroaxial distortion, making the mode suitable for identifying the interactions responsible for its softening.

To quantify the contribution of each SAMB to a phonon mode $\ket{n\bm q}$, we evaluate
\begin{align}
\langle\mathbb Z_j\rangle_{n\bm q}
&=\bra{n\bm q}\mathbb Z_j(\bm q)\ket{n\bm q},
\label{eq_Z_exp}\\
\mathbb Z_j(\bm q)&=\sum_{\bm R}\mathbb Z_j(\bm R)e^{i\bm q\cdot\bm R}.
\end{align}
Here, $\ket{n\bm q}$ is a normalized eigenvector of the full SP dynamical matrix.
The real quantity $z_j\langle\mathbb Z_j\rangle_{n\bm q}$ gives the contribution of channel $j$ to the dynamical-matrix eigenvalue.
Summing over all SAMB channels reproduces the corresponding eigenvalue $\sum_{j} z_j\langle\mathbb Z_j\rangle_{n\bm q} = \lambda_{n\bm q}=\omega_{n\bm q}^2$ of the full SP dynamical matrix.
A negative (positive) contribution lowers (raises) the mode stiffness, thereby favoring phonon softening (hardening).
We evaluate these contributions for the unstable $A_{2g}$ mode at $\Gamma$ ($\bm q=\bm0$).

Among all SAMBs in the nonferroaxial phase, the largest contribution in magnitude to the $A_{2g}$ mode comes from a nearest-neighbor O$_{6i}$--O$_{6i}$ eDM channel, $\mathbb Z_1^{(A_{1g})}$.
Its contribution is $-6.29\times10^{-3}~{{\rm Ry}/({\rm bohr}^2\,{\rm amu})}$, whereas the next-largest contribution is positive, $3.87\times10^{-3}~{{\rm Ry}/({\rm bohr}^2\,{\rm amu})}$.
The dominant eDM channel thus strongly favors the softening of the ferroaxial mode.

The dominant channel has the composite form
\begin{align}
\mathbb Z_1^{(A_{1g})}\propto
M_z^{({\rm a},A_{2g}')}\otimes M_z^{({\rm b},A_{2g}')},
\label{eq_Z1}
\end{align}
where the normalization follows the orthonormal SAMB convention and a prime denotes a time-reversal-odd basis factor. Both the atomic and bond factors transform as $A_{2g}$, giving a time-reversal-even $A_{1g}$ product. Figure~\ref{fig_samb}(a) illustrates the associated bond-centered $M_z^{\rm(a)}$ pattern.
The two oxygen triangles, \violet{$\invtriangle$ and $\triangle$}, in Fig.~\ref{fig_samb}(a), have opposite oriented-bond patterns, consistent with inversion symmetry in the chosen site convention. The corresponding matrix in the six-site O$_{6i}$ subspace can be written in block form:
\begin{align}
\mathbb Z_{1}^{(A_{1g})}
&=\frac{i}{2\sqrt{3}}
\begin{pmatrix}
B_{\invtriangle} & \bm{0} \\
\bm{0} & B_{\triangle}
\end{pmatrix}
\otimes M_z^{\rm(a)},
\label{eq_z1mateix}\\
B_{\invtriangle}&=-B_{\triangle}
=\begin{pmatrix}
0&-1&+1\\
+1&0&-1\\
-1&+1&0 \label{eq_triangle}
\end{pmatrix},
\end{align}
where the atomic matrix $M_z^{\rm(a)}$ is defined in Eq.~\eqref{eq_Qxyzx}.
Here $\mathbb Z_{1}^{(A_{1g})}$ denotes the six-site block of the dominant eDM SAMB on the O$_{6i}$ sublattice, ordered as $[(\invtriangle,1), (\invtriangle,2), (\invtriangle,3), (\triangle,1), (\triangle,2), (\triangle,3)]$.
The zero elements outside the O$_{6i}$ six-site block are omitted.
Each entry in the $6\times6$ site-space matrix represents a $3\times3$ Cartesian block through its tensor product with $M_z^{\rm(a)}$.
The prefactor $1/(2\sqrt{3})$ is fixed by the SAMB normalization: there are 12 nonzero off-diagonal $3\times3$ Cartesian blocks, each proportional to $M_z^{\rm(a)}$ with $\mathrm{Tr}[(M_z^{\rm(a)})^\dagger M_z^{\rm(a)}]=1$.
Thus $\mathrm{Tr}[(\mathbb Z_{1,6{\rm O}}^{(A_{1g})})^\dagger\mathbb Z_{1,6{\rm O}}^{(A_{1g})}]=1$.

The symmetry of this interaction can be understood from the mirror operation $\sigma_{yz}$.
As illustrated in Fig.~\ref{fig_samb}(b), the mirror exchanges the endpoints of the highlighted O$_{6i}$--O$_{6i}$ bond and reverses the axial $z$ component of the eDM vector.
Since $\mathcal D_z^{ba}=-\mathcal D_z^{ab}$, these two sign changes compensate, leaving the interaction invariant.
Thus, the eDM coupling is allowed even in the mirror-symmetric parent structure, although the $A_{2g}$ displacement mode itself breaks this symmetry.

Since $M_z^{\rm(a)}$ couples the $x$ and $y$ displacements antisymmetrically, this channel acts directly on the in-plane oxygen motions of the ferroaxial mode.
To isolate the effect of this channel, we subtract $z_1\mathbb Z_1^{(A_{1g})}$ from the full SP force-constant matrix,
\begin{align}
\Phi^{\rm SP}_{\rm removed} = \Phi^{\rm SP} - z_1\mathbb Z_1^{(A_{1g})},
\end{align}
and recalculate the phonon dispersion without readjusting the on-site terms.
The cyclic matrix $B_\triangle$ in Eq.~\eqref{eq_triangle} satisfies $B_\triangle\bm 1_3=\bm 0$, where $\bm 1_3=(1,1,1)^{\rm T}$.
Because the six oxygen sites have equal masses, the six-site block in Eq.~\eqref{eq_z1mateix} satisfies the ASR on this subspace, and $\mathbb Z_1^{(A_{1g})}(\Gamma)\bm t_\alpha=\bm 0$ for the mass-weighted uniform-translation vectors $\bm t_\alpha$ of the crystal.
Thus, its removal leaves the ASR residual unchanged:
\begin{align}
\Phi^{\rm SP}_{\rm removed}(\Gamma) \bm t_\alpha = \Phi^{\rm SP}(\Gamma) \bm t_\alpha.
\label{eq_Z1_ASR}
\end{align}
Thus no additional ASR violation is introduced by this subtraction.

As shown in Figs.~\ref{fig_fitting}(d) and \ref{fig_fitting}(e), the unstable $A_{2g}$ mode shifts to a real frequency upon removal of the dominant eDM channel.
Several other optical branches are also modified, whereas much of the low-frequency dispersion along $A$--$\Gamma$ remains nearly unchanged.
This result demonstrates that the selected eDM channel plays a major role in the softening of the ferroaxial $A_{2g}$ mode.

For comparison, the symmetric electric-quadrupole component $Q_{xy}^{\rm(a)}$ also couples the $x$ and $y$ displacements but is forbidden on the highlighted mirror-invariant bond.
Under $\sigma_{yz}$, $Q_{xy}^{\rm(a)}$ changes sign, whereas the corresponding symmetric bond factor remains unchanged under endpoint exchange [Fig.~\ref{fig_samb}(c)].
This contrast demonstrates that the symmetric $Q_{xy}^{\rm(a)}$ coupling and the antisymmetric eDM coupling are distinct interactions subject to different symmetry constraints.
This prohibition applies to the specified mirror-invariant bond and does not exclude other Cartesian-symmetric couplings on different bonds.

The mode-resolved decomposition and the channel-removal test consistently show that the nearest-neighbor O$_{6i}$--O$_{6i}$ eDM interaction provides a major negative contribution to the $A_{2g}$ mode stiffness and is important for its harmonic instability in the reconstructed model.
The $E_g$ mode remains unstable after removing this channel, indicating that the high-symmetry structure also has instabilities driven by other couplings.
Our analysis therefore isolates the eDM-induced softening of the rotational mode associated with ferroaxial order.

\section{Conclusion}\label{sec_conc}
We have identified the eDM interaction between nearest-neighbor O$_{6i}$ atoms as a major source of the ferroaxial phonon instability in ${\rm K_2Zr(PO_4)_2}$.
This interaction provides the largest negative contribution to the stiffness of the unstable zone-center $A_{2g}$ optical mode.
Removing the corresponding $\mathbb Z_1^{(A_{1g})}$ component from the reconstructed force constants eliminates the $A_{2g}$ instability without violating the ASR, demonstrating the important role of the eDM interaction in softening the rotational mode associated with ferroaxial order.

Our analysis is based on a SAMB decomposition of first-principles force constants.
Including both symmetric and antisymmetric interatomic couplings reproduces the original first-principles phonon dispersions of the nonferroaxial and ferroaxial structures, whereas retaining only the symmetric sector fails to recover the $A_{2g}$ instability.
The dominant eDM channel transforms as $A_{1g}$ and is allowed by the mirror symmetry of the nonferroaxial phase, despite coupling to an $A_{2g}$ displacement mode that breaks this symmetry.
This distinction shows that the interaction responsible for ferroaxial softening can already be present in the high-symmetry structure.
Our findings establish a microscopic connection between antisymmetric lattice interactions and ferroaxial phonon instabilities, providing a basis for further investigations of order.

\begin{acknowledgments}
The authors thank H. Kusunose for fruitful discussions.
This work was supported by JSPS KAKENHI Grant Numbers JP22H00101, JP23H04869, and JP26K22277, and by JST CREST (JPMJCR23O4 and JPMJCR2641) and JST FOREST (JPMJFR2366).
 \end{acknowledgments}

\appendix
\section{Oxygen-site geometry}
\label{app_structure}

\begin{figure}[b]
\centering
\includegraphics[width=0.74\linewidth]{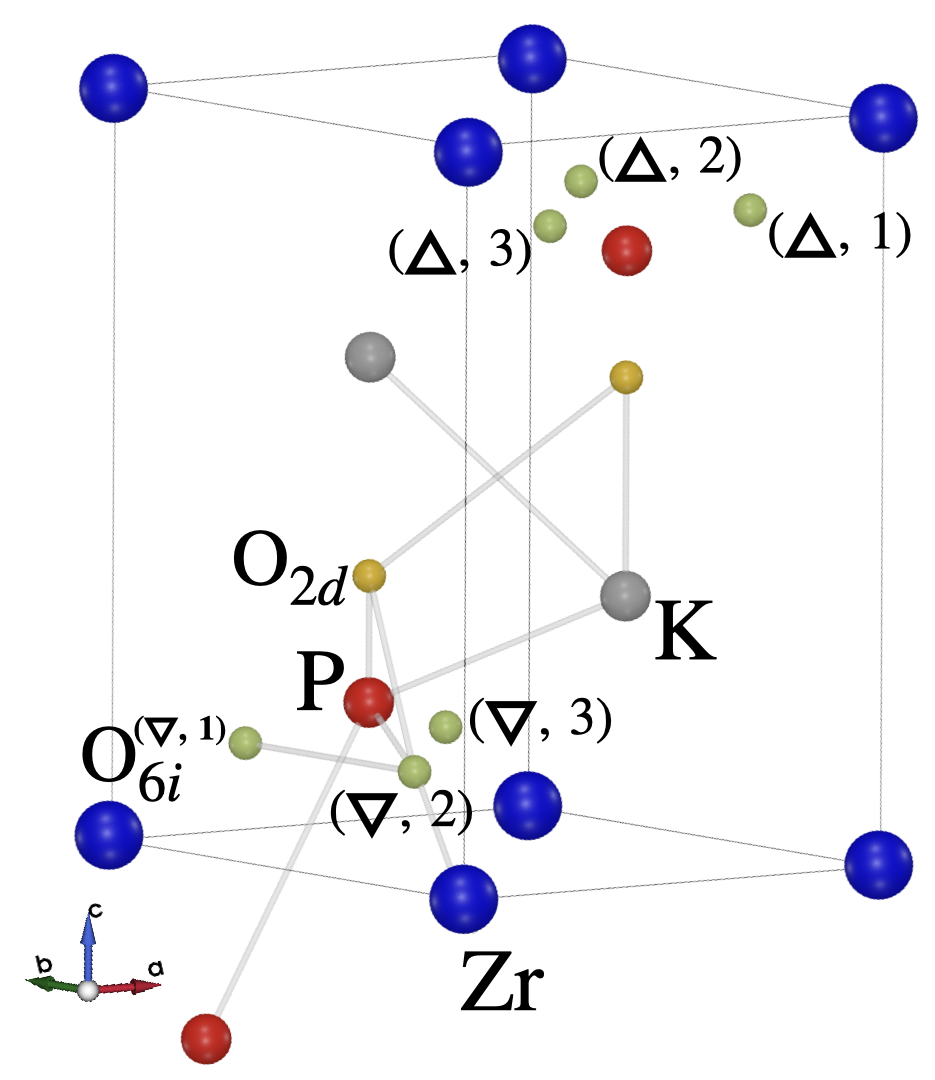}
\caption{\justifying
Nonferroaxial crystal structure of ${\rm K_2Zr(PO_4)_2}$ ($P\bar{3}m1$). Blue, red, green, orange, and gray spheres denote Zr, P, O$_{6i}$, O$_{2d}$, and K, respectively.
}
\label{fig_structure}
\end{figure}

The six O$_{6i}$ atoms form two inversion-related triangles [Fig.~\ref{fig_structure}].
We label the upper triangle by $\triangle$ and the lower triangle by $\invtriangle$, with the site ordering $1$, $2$, and $3$ chosen according to the cyclic bond convention in Eq.~\eqref{eq_z1mateix}.

\bibliography{refs}

\end{document}